\documentclass[aps,pra,reprint,superscriptaddress,amsmath,amssymb,floatfix,longbibliography,nofootinbib]{revtex4-2}

\usepackage[T1]{fontenc}
\usepackage{graphicx}
\usepackage[hidelinks]{hyperref}
\setcitestyle{super,open={},close={}}
\newcommand{\E}{\mathbb{E}}
\newcommand{\Tloss}{T_{\mathrm{loss}}}
\newcommand{\sq}{s_{\mathrm{QND}}}
\newcommand{\ed}{\eta_{\mathrm d}}
\newcommand{\dd}{\mathrm{d}}
\newcommand{\out}{\mathrm{out}}
\newcommand{\inn}{\mathrm{in}}
\newcommand{\loc}{\mathrm{loc}}

\begin{document}
\title{Quantum repeater false heralds: high-loss channel impacts}
\author{Arash Ahmadi}
\affiliation{Institut f\"ur Physik and Center for the Science of Materials Berlin (CSMB), Humboldt-Universit\"at zu Berlin, 12489 Berlin, Germany}
\author{Jasminder S. Sidhu}
\affiliation{Dahlem Center for Complex Quantum Systems, Freie Universit\"at Berlin, 14195 Berlin, Germany}
\affiliation{School of Mathematical and Physical Sciences, University of Sheffield, Sheffield, S3 7RH, United Kingdom}
\author{Patrick M. Ledingham}
\affiliation{Optoelectronics Research Centre, University of Southampton, Southampton SO17 1BJ, United Kingdom}
\author{Markus Krutzik}
\affiliation{Institut f\"ur Physik and Center for the Science of Materials Berlin (CSMB), Humboldt-Universit\"at zu Berlin, 12489 Berlin, Germany}
\affiliation{Ferdinand-Braun-Institut, Gustav-Kirchhoff-Str. 4, 12489 Berlin, Germany}
\author{Daniel K. L. Oi}
\email{daniel.oi@strath.ac.uk}
\affiliation{SUPA Department of Physics, University of Strathclyde, Glasgow, G4 0NG, United Kingdom}
\author{Mustafa G\"undo\u{g}an}
\email{mustafa.guendogan@physik.hu-berlin.de}
\affiliation{Institut f\"ur Physik and Center for the Science of Materials Berlin (CSMB), Humboldt-Universit\"at zu Berlin, 12489 Berlin, Germany}

\begin{abstract}
Heralding the arrival of photonic qubits at remote quantum memories is a crucial operation in many quantum repeater architectures. Here we investigate the largely overlooked impact of false arrival heralds in highly lossy channels. Falsely confirmed links with missing photons can propagate through successive nesting levels, leading to failed swaps and repeated link preparation. Together with the additional memory modes occupied by false heralds, this imposes more stringent requirements on quantum memories. For a four-link repeater with 32 dB loss per arm and a pair generation probability of 0.02 per trial, we find that a false herald probability of $10^{-3}$ reduces the detected rate by nearly five orders of magnitude, even with unlimited memory capacity and no retrieval decay. At fixed pair rate and false herald probability per trial, lower pair probabilities require higher pump repetition rates or more multiplexed channels, increasing false heralds and memory demand. Our findings highlight the advantages of near-deterministic entanglement sources and the importance of reliable arrival heralding in highly lossy channels.\end{abstract}
\maketitle

\section{Introduction}

Quantum networks distribute entanglement between distant users for communication, computation and sensing~\cite{Kimble2008,Wehner2018}. Direct distribution of entanglement through optical fibre becomes exponentially less efficient with distance, and the no-cloning theorem prevents noiseless deterministic amplification of an unknown quantum state~\cite{Dieks1982,WoottersZurek1982}. Quantum repeaters instead divide the connection into independent elementary links and conditionally join them by entanglement swapping~\cite{Briegel1998,Sangouard2011,Azuma2023} where a joint measurement at a shared station can entangle the more distant qubits. Memories hold an established link while their neighbor is prepared, avoiding the need for both transmissions to succeed simultaneously, allowing for sub-exponential scaling of the entanglement distribution rate with fibre length.

Satellite links offer a way to extend quantum repeaters from regional to global distances~\cite{Boone2015,Gundogan2021, Liorni2021, Goswami2025}, with entanglement distribution and entanglement-based cryptography already demonstrated over ground separations exceeding $1000$ km~\cite{Yin2017,Yin2020}. Satellite links can nevertheless suffer substantial optical losses as well as requiring line-of-sight. Although most of the path lies outside the atmosphere where loss scales quadratically due to diffraction, beam spreading, pointing errors and limited collection apertures can still lead to $30$ dB or more of attenuation in a single satellite--ground arm~\cite{Lu2022}. At this loss level, only one photon in a thousand survives, and the probability that photons survive two independent arms falls to one in a million. Terrestrial heralded repeaters, on the other hand, can operate with much shorter elementary links of a few tens of kilometres, with representative fibre losses of about $5$--$10$ dB~\cite{Krutyanskiy2023,VinayKok2017}, though at the cost of added repeater stations to span a given overall end-to-end distance. For a satellite downlink, even a receiver directly below the satellite is separated from it by the orbital altitude which cannot easily be reduced to below 300~km and is typically assumed to be $\sim 500$ km. Regardless of ground station separation, the space--ground optical path length cannot be reduced to the same level as for terrestrial networks~\cite{Boone2015,Gundogan2021}.

\begin{figure*}[t]
\includegraphics[width=\textwidth]{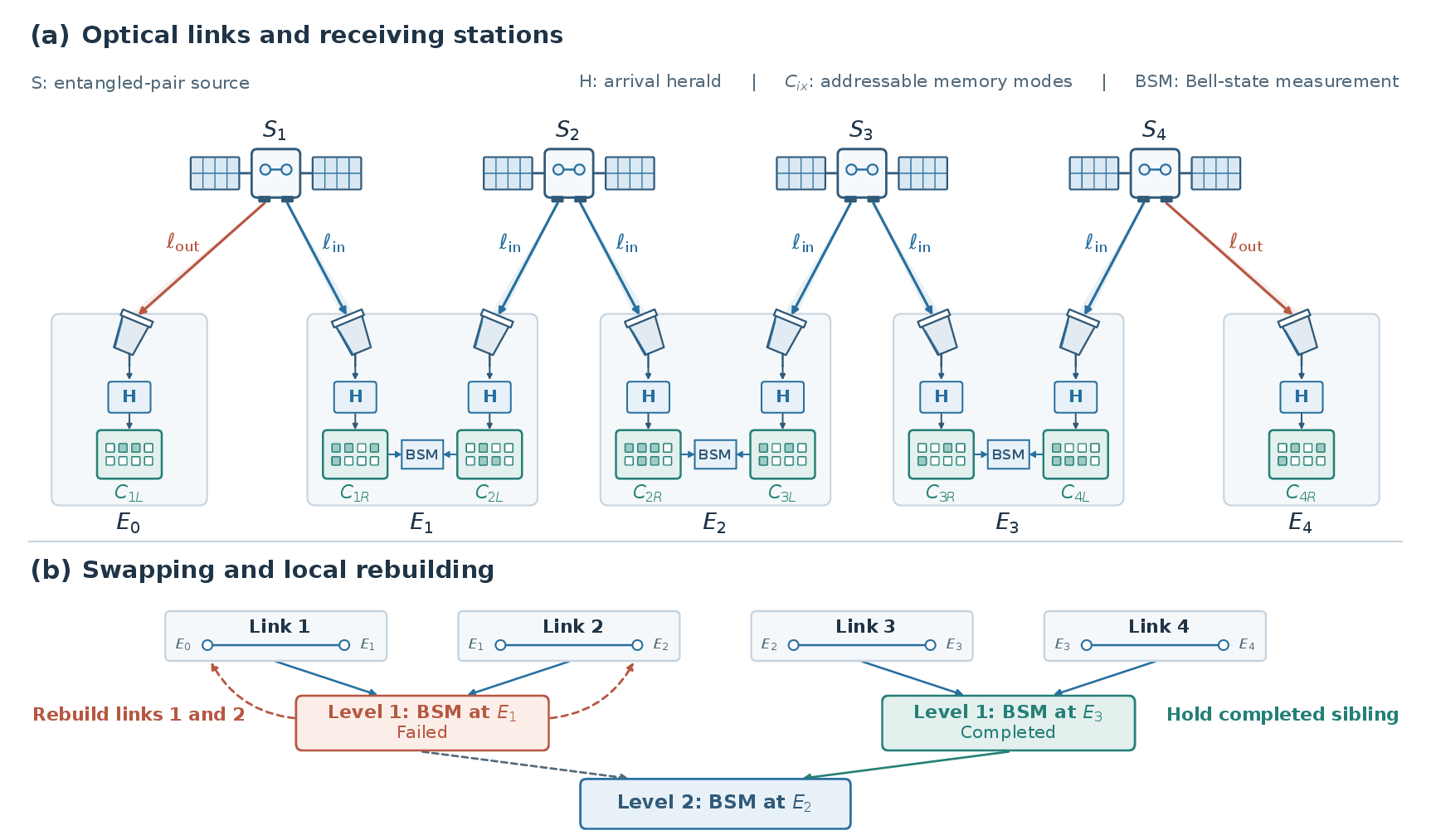}
\caption{\textbf{Quantum repeater architecture and recursive entanglement swapping.} (a) Four-link repeater ($n=2$ nesting levels) with satellite-based entangled photon-pair sources $S_1,\ldots,S_4$ and ground stations $E_0,\ldots,E_4$. Incoming photons are collected by telescopes and directed to arrival heralding interfaces (H). On an accepted herald, the receiver attempts a write if a memory mode is free. The labels $C_{ix}$ denote the capacities $C_{i,x}$ of the memory banks, where $i$ denotes the elementary link and $x\in\{L,R\}$ its left or right receiver. The intermediate stations have two dedicated memory banks whose retrieved photons are sent to a Bell-state measurement (BSM), shown as a two-input block. The optical  (dB) losses (labelled $\ell_{\out}$ and $\ell_{\inn}$ in the schematic) are denoted by $\mathcal L_{\out}$ for the two outermost arms and $\mathcal L_{\inn}$ for the remaining six arms. (b) Recursive swapping sequence for a binary repeater with $m=2^n$ elementary links. The first nesting level connects links 1 and 2 at $E_1$ and links 3 and 4 at $E_3$. If the BSM at $E_1$ produces no accepted detection pattern, links 1 and 2 must be re-prepared, while the completed segment on the right remains stored. Once both segments are ready, a final BSM at $E_2$ connects the two outermost stations.}
\label{fig:architecture}
\end{figure*}

Several satellite-repeater proposals place entangled-photon sources in orbiting nodes separate from the receiving memories. The sources can be satellites feeding ground-based repeaters~\cite{Boone2015,Ji2026,Dawar2026}, or dedicated satellites transmitting to other satellite repeaters~\cite{Gundogan2021,Liorni2021, Wallnofer2022,Meister2025}. In either geometry, photons cross lossy free-space links before reaching the memories. We study this arrangement when receivers use arrival heralds to allocate memory modes to heralded slots, leaving unheralded slots unused.

Even when a deterministic source emits a photon on every pulse, high channel loss leaves a sparse and stochastic sequence of photons in the expected time/spectral bins at the receiver~\footnote{We will denote a single time-spectral bin as a signal slot and the trial rate as the source pulse repetition frequency times the number of spectral bins. For the purposes of our analysis, we do not distinguish between how slots are implemented in terms of temporal or spectral multiplexing.}. In this sense, the received photon stream resembles that of a highly probabilistic source. Arrival heralding provides information about which arrival slots contain photons without measuring the encoded qubit, allowing successfully received photons to be stored in quantum memories. Such heralding may be achieved through quantum nondemolition (QND) detection, teleportation~\cite{Peng2026}, or a suitable storage interface~\cite{Kok2002,Reiserer2013,Kalb2015}. We characterise these interfaces by the rate of trials they can process and the probabilities of accepting a herald with and without an incoming signal photon. We note that background light can also produce the same effect as false heralds of source photons.

A false herald can trigger a memory write even when no photon has arrived. The receiver must usually allocate a memory mode and attempt storage before learning whether the remote end accepted the same trial. The two ends may also find matching herald records and confirm a link even when one or both qubits are missing. Since a successful entanglement swap at an intermediate node does not certify the presence of the remaining endpoint qubits, such errors can propagate to higher nesting levels. Dark counts in the detectors used for entanglement generation and swapping have been studied extensively~\cite{Brask2008,Guha2015,MeyerScott2016,Wallnofer2024}, and false positives in nondestructive photon detection have also been characterized experimentally~\cite{Niemietz2021}. Here we quantify how falsely confirmed links reduce the end-to-end rate through failed swaps and repeated link preparation, and how false arrival heralds slow the approach to asymptotic performance with unlimited memory slots.

Multimode memories help by allowing new attempts while earlier arrivals wait for classical confirmation~\cite{Collins2007,Simon2007,Afzelius2009}. Boone et al. use the number of arrivals during this waiting time to estimate how many modes are needed~\cite{Boone2015}. With imperfect heralding, however, the memory must also accommodate false heralds, and the required capacity can grow even when the true number of received photons does not. Building on methods for calculating waiting times~\cite{Shchukin2019,Brand2020,Kamin2023,Goodenough2025}, we follow the occupation and coherence of endpoint memories as accepted segments are joined or rebuilt.
Our model allows unequal arm losses and receiver efficiencies, though for the numerical examples we consider identical receivers and equal arm losses for simplicity of exposition.

\section{Results}

\subsection{Heralding in a nested repeater}

Figure~\ref{fig:architecture} shows a repeater with binary nesting and $m=2^n$ elementary links, where $n$ is the number of nesting levels. The elementary links (level zero) are numbered $i=1,\ldots,m$ from left to right, each with a photon-pair source $S_i$. We label the receivers $(i,x)$, with $x\in\{L,R\}$ denoting the left and right receivers of link $i$, respectively. At each internal station $E_i$, receivers $(i,R)$ and $(i+1,L)$ perform swapping through a BSM. The chain thus has $2m$ receivers and $m-1$ intermediate swapping stations. The memory capacity $C_{i,x}$ is the number of independently addressable storage modes available at receiver $(i,x)$. A mode remains allocated even if the attempted write stores no photon due to a false herald.

We use the memory as a buffer for arrivals pending classical confirmation, as in temporally multiplexed repeaters~\cite{Simon2007,Boone2015}, with independently reusable modes and on-demand readout of the selected qubit. A random access memory can implement this operation~\cite{Jiang2019RandomAccess,Zhang2024Programmable}. Once a link is confirmed, the corresponding qubits remain stored until they are needed for swapping (Supplementary Note~6).

\begin{table*}[t]
\caption{\textbf{Parameters for the four-link rate calculations.} The losses of 25 and 32 dB per arm represent illustrative high-loss optical links, while the 6 ms confirmation time corresponds to a one-way classical path of approximately 1800 km. The parameters used for Fig.~\ref{fig:capacity} are specified in its caption. Device efficiencies and storage properties are illustrative targets, not a combination demonstrated in one device~\cite{Yang2016,Lei2023}.}\label{tab:parameters}
\begin{ruledtabular}
\begin{tabular}{lcc}
Quantity & Symbol & Figures~\ref{fig:finite} and \ref{fig:phase}\\
Number of elementary links & $m=2^n$ & $4$ ($n=2$)\\
Optical loss per arm & $\mathcal L$ & $25,32$ dB\\
Source trial rate & $R_{\mathrm{mode}}$ & $10^9~\mathrm{s}^{-1}$\\
Pair probability per trial & $\mu$ & $0.02$\\
True herald probability & $q_{\mathrm{true}}\equiv q$ & $0.50$\\
False herald probability & $q_{\mathrm{false}}\equiv d$ & $0,10^{-4},10^{-3}$ (capacity); $0,10^{-3}$ (lifetime)\\
Write/read efficiency at zero storage time & $\eta_0$ & $0.80$\\
Output survival after a genuine herald & $\sq$ & $0.80$\\
Swap and final detector efficiency & $\ed$ & $0.90$\\
Intrinsic BSM success probability & $b$ & $1/2$\\
Elementary confirmation time & $\tau$ & $6$ ms\\
Swap notification time scale & $\tau_c$ & $6$ ms\\
Level-$k$ notification time & $\sigma_k$ & $2^{k-1}\tau_c$\\
Retrieval lifetime & $\Tloss$ & $\infty$ (capacity scan), $0.05$--$100$ s (lifetime scan)\\
Capacity per receiver in lifetime scan & $C$ & $C_0=184$ or $C_d=1800$ (fixed)\\
Logical-qubit coherence time & $T_2$ & Not included in rate curves\\
Admission model & -- & Poisson\\
False herald output & -- & Vacuum\\
Write/read failures & -- & Unheralded\\
Queues, storage-age cutoff and detector false clicks & -- & None\\
\end{tabular}
\end{ruledtabular}
\end{table*}

We consider pulsed photon-pair sources. Each pump pulse defines one trial per optical channel tested for photon arrival. For source $i$ with pump repetition rate $f_{\mathrm{rep},i}$ and $N_i$ multiplexed channels processed independently by the receivers, the source trial rate is $R_{\mathrm{mode},i}=f_{\mathrm{rep},i}N_i$ representing total number of signal slots. For a single channel, the trial rate is simply the pump repetition rate. We assume that source $i$ emits an ideal Bell pair with probability $\mu_i$ per such trial and vacuum otherwise, ignoring multi-pair production for simplicity. The pair rate $R_{s,i}$ within these trials and the single-photon transmission probability $p_{i,x}$ of arm $(i,x)$ are then given by
\begin{equation}
R_{s,i}=R_{\mathrm{mode},i}\mu_i,\qquad p_{i,x}=10^{-\mathcal L_{i,x}/10}.
\label{eq:source}
\end{equation}
Here $\mathcal L_{i,x}$ is the optical loss in dB, including propagation, collection, and coupling up to the heralding interface.

To isolate the effects of imperfect heralding, we omit the source and receiver indices in the following derivation and consider identical heralding interfaces. Let $G$ denote the event that the signal photon arrives at the heralding interface in a trial, $\neg G$ the complementary event that no signal photon arrives, and $H$ an accepted herald. We define the true herald probability $q=\Pr(H\mid G)$ and the false herald probability $d=\Pr(H\mid\neg G)$. An arriving photon is missed with probability \(1-q\), while a herald is generated in the absence of a photon with probability \(d\). A vacuum input can arise either because no pair was emitted, with probability $1-\mu$, or because a pair was emitted but the photon travelling to this receiver was lost, with probability $\mu(1-p)$. These mutually exclusive events give $\Pr(\neg G)=(1-\mu)+\mu(1-p)=1-\mu p$. Assuming independent receiver errors and the same response to vacuum in both cases, the probability of a genuine input after a local herald is
\begin{equation}
\rho^{\loc}=\Pr(G\mid H)=\frac{\mu pq}{\mu pq+(1-\mu p)d}.
\label{eq:local}
\end{equation}
At low input photon probabilities, false heralds can dominate even for large $q$. Both $q$ and $d$ must therefore be characterised at the same operating point.

When a local herald is received and a memory mode is free, the controller allocates that mode and attempts storage. If all modes are allocated, the request is rejected. The two receivers at either end of the same link exchange trial labels and admission decisions, releasing unmatched memory modes after classical confirmation. The first pair of matching heralds for which both receivers have allocated memory modes is used to establish the elementary link, although one or both qubits may be missing. We consider one end-to-end entanglement distribution round at a time, using multimode memories to accelerate elementary-link preparation. Once a link is confirmed, the two receivers stop loading new photons and release the remaining allocated modes.
Neighbouring segments are prepared in parallel and joined by a BSM once both are ready. A swap succeeds when the BSM produces the accepted detection pattern, which requires both inner photons in our model. If the BSM fails, the two constituent segments are prepared again, while any neighbouring segment already established remains stored, as illustrated in Fig.~\ref{fig:architecture}b. We retain one selected segment per branch, without queues, purification or an age cutoff. Storage cutoffs and alternative swapping strategies have been studied in Refs.~\cite{Santra2019,Rozpedek2018,Shchukin2022}.
\subsection{End-to-end detected rate}

\begin{figure*}[t]
\centering
\includegraphics[width=\textwidth]{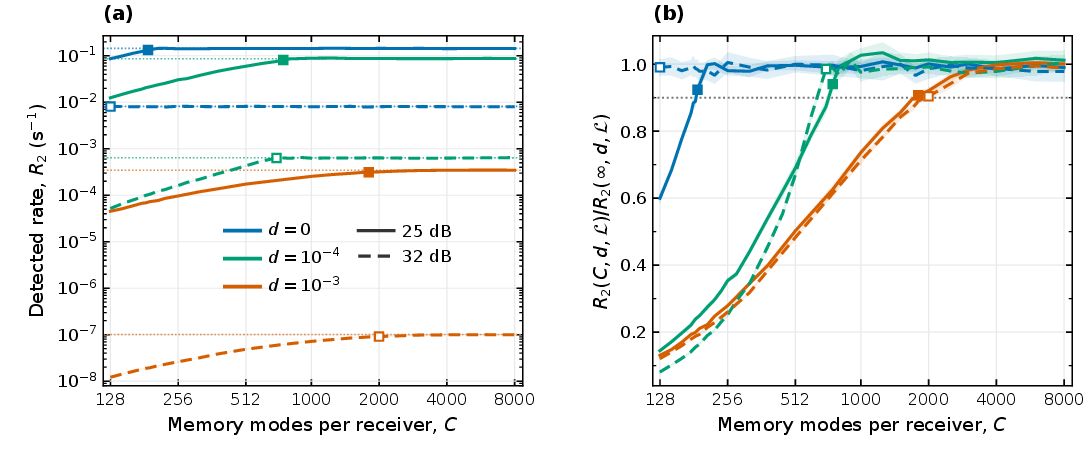}
\caption{\textbf{End-to-end detected rate versus memory capacity.} \textbf{(a)} Absolute end-to-end detected rate $R_2$. \textbf{(b)} The same rate normalised to the independently estimated unlimited-capacity rate at the same arm loss and false herald probability $d$. Blue, green and orange denote $d=0$, $10^{-4}$ and $10^{-3}$, respectively. Solid and dashed curves denote arm losses of 25 and 32 dB. All curves use $n=2$, with the remaining parameters as in Table~\ref{tab:parameters}. Time-dependent retrieval decay is disabled; the combined efficiency at zero storage time $\eta_0\sq=0.64$ remains included. Filled (25 dB) and open (32 dB) squares mark the first tested capacity for which the estimated mean rate reaches at least $90\%$ of its unlimited-capacity value. The thin dotted lines in (a) show the unlimited-capacity reference rates. The dotted horizontal line in (b) marks the $90\%$ threshold. Light shading indicates nominal pointwise $90\%$ normal confidence intervals ($\pm1.645$ batch standard errors). In (a), these intervals are barely visible on the logarithmic scale. Each point and reference uses five independent batches of 2000 elementary preparation samples and 10000 accepted level-1 segment samples per batch. The intervals in (b) include the uncertainty in the reference rates. The rate includes final endpoint photodetections.}
\label{fig:finite}
\end{figure*}

For four elementary links ($n=2$), we consider the cases with losses of 25 or 32 dB per arm and compare $d=0$, $10^{-4}$ and $10^{-3}$ (Table~\ref{tab:parameters}). To separate the effect of heralding and finite capacity from retrieval decay, we first set $\Tloss=\infty$ (Fig.~\ref{fig:finite}). The write/read efficiency at zero storage time $\eta_0=0.80$ and photon survival after QND detection $\sq=0.80$ are also included, along with detector inefficiency and swapping probability. The end-to-end detected rate $R_2$ counts successful final swaps with detection of both endpoint photons (Eq.~\eqref{eq:rate}). False arrival heralds are included in link preparation, while false clicks during swapping and final photodetection are excluded.

Figure~\ref{fig:finite}a shows the detected rate as a function of memory capacity. In the limit of unlimited capacity (dotted lines), the rate for 25 dB loss per arm falls from $1.44\times10^{-1}$ to $3.46\times10^{-4}~\mathrm{s}^{-1}$ as $d$ increases from zero to $10^{-3}$, a factor of about $4.2\times10^2$. For 32 dB loss, the same increase in $d$ reduces the unlimited-capacity rate from $8.16\times10^{-3}$ to $1.01\times10^{-7}~\mathrm{s}^{-1}$, a factor of about $8.1\times10^{4}$. Even with an unlimited number of memory modes, falsely heralded links can lead to unsuccessful swapping attempts that waste truly successful trials. At $d=10^{-3}$ and 25 dB per arm, Eq.~\eqref{eq:pi} gives $\xi=0.0449$, meaning that only $4.49\%$ of trials with matching heralds at both ends of a link have two genuine inputs, even before write and read losses. When an inner photon is missing, the swap fails and the affected segment must be rebuilt. However, if both inner photons are present, the BSM can succeed even when one or both outer photons are missing. Since a successful entanglement swap does not certify the presence of the remaining endpoint qubits, falsely confirmed links can propagate to higher nesting levels, causing unsuccessful swapping attempts and repeated link preparation.

\subsection{Finite Mode Capacity Scaling with False Heralds}

We now consider the scaling of end-to-end entanglement distribution with memory mode capacity and the effect of false herald rate. During memory loading, heralds are generated at a mean rate \(\lambda\), each requiring a free memory mode. We denote by $\tau$ the one-way confirmation time for the exchange of herald records and admission decisions. The mean number of allocation requests offered to a continuously loading receiver during this interval is $M_{\mathrm{off}}$.
\begin{align}
\lambda&=R_{\mathrm{mode}}[\mu pq+(1-\mu p)d],\label{eq:lambda}\\
M_{\mathrm{off}}&=\lambda\tau.
\label{eq:load}
\end{align}
$M_{\mathrm{off}}$ counts all potential requests, including those rejected if no memory mode is free.
A receiver starts with all modes free and releases unmatched reservations individually after confirmation. To establish a link, both receivers must have a free memory mode when both receivers register heralds for the same trial. If either memory is full, the trial cannot be selected, even if the other receiver has space. The probability of blocking therefore depends on the times of the heralds and the release of previously allocated modes at both receivers.

For $q=1$ and $d=0$, Eq.~\eqref{eq:load} gives $M_{\mathrm{off}}=R_s p\tau$, recovering Boone et al.'s estimate based on the mean arrival rate~\cite{Boone2015}. Our definition of $R_s$ already accounts for the probability of pair generation. Boone et al. use the maximum transmission during a satellite pass and a confirmation time $\tau=L_0/c$, where $L_0$ is the elementary link length and $c$ is the classical signal speed. Memory allocation during classical communication has also been considered in quantum network protocols and satellite repeaters~\cite{Dahlberg2019,Fittipaldi2024}. Here, $q<1$ accounts for missed photons and $d>0$ introduces additional memory allocations due to false heralds. We derive a sufficient memory capacity $C_{\mathrm{cert}}$ in the Methods subsection ``\hyperref[sec:admission]{Admission and the capacity bound}'' by bounding the probability that finite capacity changes link selection within a given observation time.

Substituting $R_{\mathrm{mode}}=R_s/\mu$ into Eqs.~\eqref{eq:lambda} and \eqref{eq:load} gives, at fixed pair rate $R_s$,
\begin{equation}
M_{\mathrm{off}}=R_s\tau\left[pq+\left(\frac1\mu-p\right)d\right].
\label{eq:fixedsource}
\end{equation}
At fixed $R_s$, $p$, $q$, $d$ and $\tau$, reducing occupation $\mu$ but compensating by increasing $R_\text{mode}$ leaves the demand from genuine photons unchanged but increases the demand from false heralds approximately as $1/\mu$, provided the pump repetition rate $f_\text{rep}$ or the number of independently processed channels ($N_i$) can be increased accordingly. If the heralding interface tests several pulses or channels together, the trial rate and pair statistics must refer to those combined tests. At $d=0$, additional vacuum trials do not require memory allocations. False heralds alone contribute $M_{\rm false}=R_s\tau(1/\mu-p)d$, which approaches $R_s\tau d/\mu$ when $\mu p\ll1$, as occurs at high loss or low occupation. For a deterministic source, $\mu=1$, the contribution from trials in which no pair was emitted disappears and the false herald term becomes $R_s\tau(1-p)d$.

Channel spacing, photon duration, memory acceptance, routing and detector recovery limit the number of usable channels $N_i$ and the pump repetition rate $f_{\mathrm{rep},i}$ that the receiver can support~\cite{Sinclair2014,Zhang2024Programmable}. If the receiver cannot increase the trial rate as $\mu_i$ falls, the emitted pair rate decreases according to Eq.~\eqref{eq:source}.

\begin{figure*}[t]
\centering
\includegraphics[width=\textwidth]{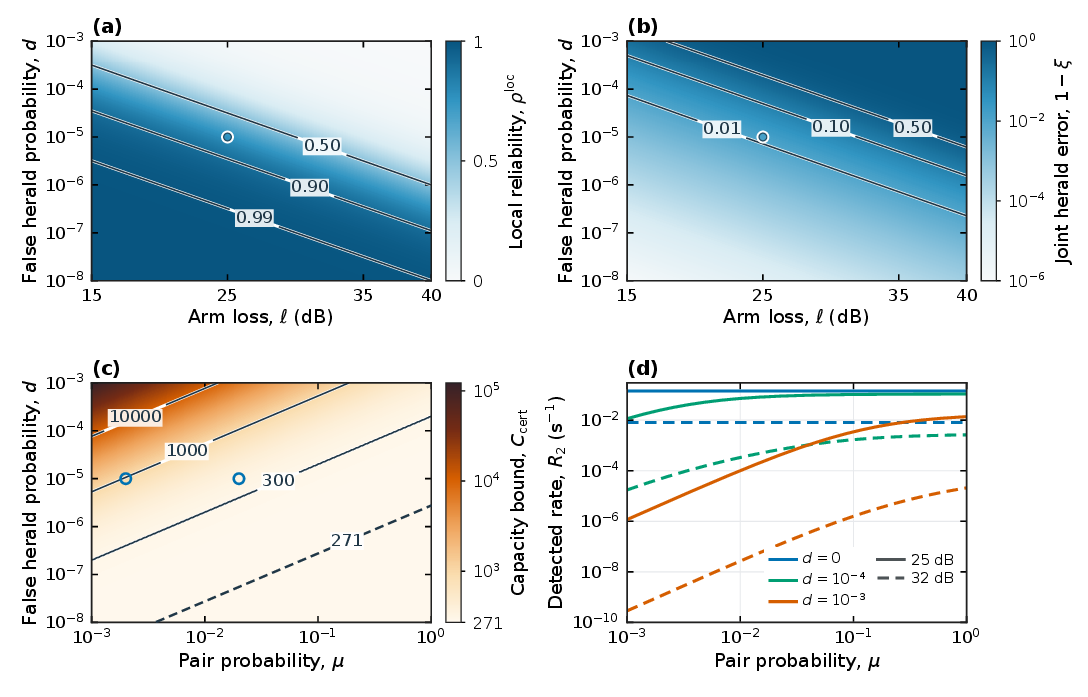}
\caption{\textbf{Herald reliability, memory capacity and detected rate.} \textbf{(a)} Probability of a genuine input after one local herald. \textbf{(b)} Probability $1-\xi$ that at least one signal photon is absent at the receiver inputs, conditioned on matching heralds on a symmetric elementary link. The colour scale in (b) is logarithmic. Both use $\mu=0.02$ and $q=0.50$. The loss $\ell$ on the horizontal axes corresponds to $\mathcal L$ in Eq.~\eqref{eq:source}. Contours in (a) mark $0.50$, $0.90$ and $0.99$, and those in (b) mark $0.50$, $0.10$ and $0.01$. The point has 25 dB loss per arm and $d=10^{-5}$. \textbf{(c)} A conservative number of memory modes sufficient for eight links at fixed $R_s=20$ MHz, 25 dB per arm, $q=0.50$ and $\tau=6$ ms. With this capacity, the probability that blocking changes a selection within one second is at most $1\%$. The two blue circles mark $\mu=0.002$ and $0.02$, both at $d=10^{-5}$. Moving vertically at fixed $\mu$ shows the additional capacity required as false heralds become more frequent. The dashed contour marks the boundary below which the same capacity bound of 271 modes per receiver as for $d=0$ is obtained. \textbf{(d)} Asymptotic end-to-end detected rate in the limit of unlimited memory capacity ($C\to\infty$) for each false herald probability $d$, for four elementary links at fixed $R_s=20$ MHz and without retrieval decay. Blue, green and orange denote $d=0$, $10^{-4}$ and $10^{-3}$, respectively. Solid and dashed curves denote 25 and 32 dB per arm. The trial rate $R_{\mathrm{mode}}=R_s/\mu$ varies with $\mu$, while the remaining parameters are as in Table~\ref{tab:parameters}. The curves are obtained by deterministic evaluation of the renewal model. The probabilities $\mu$ and $d$ are defined per trial. The reliability panels concern photons at the receiver inputs. The rate in (d) includes memory write/read losses, QND survival, swapping and final endpoint detection.}
\label{fig:capacity}
\end{figure*}

In the analytical example of Fig.~\ref{fig:capacity}, with $d=10^{-5}$ and the source and timing parameters in Table~\ref{tab:parameters}, each receiver is offered, on average, $189.7$ requests from genuine photons and $60.0$ from false heralds during one confirmation interval. Although only $76\%$ of the local heralds correspond to an arriving photon, $98.56\%$ of the trials with matching heralds correspond to the arrival of both photons (Fig.~\ref{fig:capacity}a,b, where $1-\xi=0.0144$ in (b)). Reducing $\mu$ from $0.02$ to $0.002$ at the same pair rate of $20$ MHz, but with $R_{\mathrm{mode}}$ increased from 1 to 10 GHz, raises the mean number of memory requests from $249.7$ to $789.7$. For eight links observed over one second, the sufficient capacity $C_{\mathrm{cert}}$ from Eq.~\eqref{eq:ccert}, with a probability of at most $1\%$ that blocking changes a selection, is $343$ and $957$ modes per receiver at $\mu=0.02$ and $\mu=0.002$, respectively. In the absence of false heralds ($d=0$), the bound is $271$ modes for both values of $\mu$, since the photon-pair rate is held constant. At $d=10^{-3}$ and $\mu=0.02$, the same capacity bound for eight links gives $6675$ modes, $24.63$ times the $d=0$ value. As $\mu$ approaches unity, considerably fewer memory modes are required. For deterministic pair generation ($\mu=1$), the capacity bound falls to 413 modes per receiver at $d=10^{-3}$ and to 273 modes at $d=10^{-5}$, the latter being close to the $d=0$ value of 271 modes indicated by the dashed contour in Fig.~\ref{fig:capacity}c.

Figure~\ref{fig:capacity}d shows the end-to-end detected pair rate $R_2$ for four elementary links in the limit of unlimited memory capacity for each $d$, without retrieval decay. At fixed pair rate, increasing $\mu$ whilst reducing $R_\text{mode}$ reduces the number of false heralds without changing the rate of genuine heralds. For $d=10^{-3}$, increasing $\mu$ from 0.02 to unity decreases $R_{\mathrm{mode}}$ from 1 GHz to 20 MHz, a factor of 50, and increases the detected rate by factors of approximately 40 and 210 at 25 and 32 dB per arm, respectively. In the absence of false heralds, the detected rate is independent of $\mu$. Even with deterministic pair generation, however, at 32 dB and $d=10^{-3}$ the detected rate remains nearly 400 times lower than for $d=0$.

\subsection{Finite Capacity Approach to Asymptotic Limit}

As the number of memory modes increases, fewer heralds are rejected because the memory is full. We use the detected rate $R_2(\infty,d)$ obtained with an unlimited number of memory modes as a reference for each arm loss and false herald probability $d$. For each arm loss $\mathcal L$ and false herald probability $d$, we define $C_{90}(\mathcal L,d)$ as the smallest tested capacity for which the estimated rate ratio $R_2(C,d)/R_2(\infty,d)$ is at least $0.90$.

For $d=0$ at 25 dB, Eq.~\eqref{eq:load} gives $M_{\mathrm{off}}=R_s p q\tau\simeq190$ memory requests per receiver during confirmation, and the rate approaches saturation at about 250 modes, consistent with Boone et al.'s multimode scaling after accounting for $q$~\cite{Boone2015}. False heralds occupy additional memory modes, so considerably more capacity is needed to maintain the same fraction of the unlimited-capacity rate. In Fig.~\ref{fig:finite}b, the first tested capacities reaching $90\%$ of the unlimited-capacity mean rates at 25 dB are $188$, $750$ and $1800$ modes per receiver for $d=0$, $10^{-4}$ and $10^{-3}$, respectively. At 32 dB, the corresponding values are $128$, $700$ and $2000$. For $d=10^{-4}$, the estimated means straddle the threshold between $700$ and $750$ modes at 25 dB and between $600$ and $700$ modes at 32 dB. The dashed blue curve already retains $99.1\%$ of the unlimited-capacity rate at $C=128$, the smallest capacity tested. With no false heralds, the additional 7 dB of loss reduces the mean number of memory requests during confirmation from about $190$ to $38$ per receiver. Blocking is therefore negligible over the sampled capacities, and the estimated $90\%$ capacity is at most $128$ modes.

With false heralds, however, the second term in Eq.~\eqref{eq:lambda} becomes nearly independent of transmission when $\mu p\ll1$. At $d=10^{-3}$, increasing the loss from 25 to 32 dB reduces the mean number of memory requests during confirmation from $6189$ to $6038$, a decrease of only $2.5\%$. In the absence of memory blocking, the mean time to obtain matching heralds, $1/r$ from Eq.~\eqref{eq:pi}, is also similar at the two losses ($0.90$ and $0.99$ ms, respectively). This explains why the orange curves in Fig.~\ref{fig:finite}b nearly coincide. At $d=10^{-4}$, the mean number of requests decreases from $790$ to $638$, but the mean waiting time for matching heralds increases from about $15$ to $75$ ms. The receivers can then continue loading for longer, giving false heralds more time to fill the memory banks before a trial is selected. The required number of memory modes therefore depends on how frequently individual heralds occur and how long the receivers must wait for matching heralds. As $p\to0$ at fixed nonzero $d$, Eq.~\eqref{eq:load} gives $M_{\mathrm{off}}\to R_{\mathrm{mode}}\tau d$.

Despite the near overlap of the orange curves in Fig.~\ref{fig:finite}b, the corresponding absolute rates in Fig.~\ref{fig:finite}a differ by a factor of about $3.4\times10^{3}$. With retrieval decay disregarded, the conditional photon recovery probabilities at fixed loss and $d$ are independent of capacity, with the reduction in the normalised rate arising from the additional time needed to establish links when memory modes are unavailable.

\begin{figure}[!tbp]
\centering
\includegraphics[width=\columnwidth]{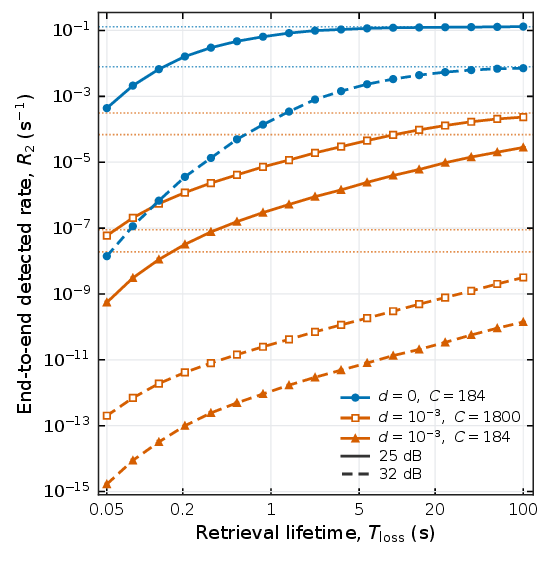}
\caption{\textbf{End-to-end detected rate versus retrieval lifetime.} The four-link benchmark is evaluated for $(d,C)=(0,C_0)$, $(10^{-3},C_0)$ and $(10^{-3},C_d)$, with fixed capacities $C_0=184$ and $C_d=1800$ modes per receiver. Solid curves show 25 dB loss per arm and dashed curves show 32 dB loss per arm. Retrieval survival is $\sq\eta_0\exp(-t/\Tloss)$, with zero-time efficiencies retained. Each horizontal dotted line gives the independently estimated rate without retrieval decay for the same loss, $d$ and $C$. Error bars span two standard errors across independent simulation batches and are mostly smaller than the markers at this scale. Each point and reference uses five independent batches of 2000 elementary preparation samples and 10000 accepted level-1 segment samples per batch. All rates include final endpoint detection.}
\label{fig:phase}
\end{figure}

\subsection{Retrieval lifetime at fixed capacities}

So far, we have assumed that the memory retrieval efficiency remains constant throughout storage. For the lifetime scan we hold the capacities fixed at $C_0=184$ and $C_d=1800$ modes per receiver and compare losses of 25 and 32 dB per arm. We vary the retrieval lifetime for $(d,C)=(0,C_0)$, $(10^{-3},C_0)$ and $(10^{-3},C_d)$. Figure~\ref{fig:phase} uses 17 logarithmically spaced lifetimes from $0.05$ to $100$ s. The probability of recovering a photon after a storage time $t$ is $\sq\eta_0e^{-t/\Tloss}$. For these rate curves we take $T_2=\infty$, so retrieval loss reduces the number of detected pairs without dephasing the recovered qubits, as is typical for ensemble-based quantum memories.

At $\Tloss=100$ s, the estimated rate for $d=0$ at 25 dB is statistically consistent with its no-decay value (rate ratio $1.009\pm0.007$, one standard error). At 32 dB it retains $90.5\%$ of the no-decay rate. For $d=10^{-3}$ and $C_0$, the corresponding retentions are $40.7\%$ and $0.74\%$. Increasing the capacity to 1800 modes raises these fractions to $74.7\%$ and $3.55\%$, respectively. Supplementary Fig.~S1 shows the rate retention at both losses.

At $\Tloss=0.05$ s, increasing the memory capacity from $C_0=184$ to $C_d=1800$ at $d=10^{-3}$ raises the detected rate from $5.52\times10^{-10}$ to $5.90\times10^{-8}~\mathrm{s}^{-1}$ at 25 dB per arm, an increase of about $107$ times. At 32 dB, the corresponding rates are $1.67\times10^{-15}$ and $2.00\times10^{-13}~\mathrm{s}^{-1}$, an increase of about $120$ times. Despite these large relative improvements, the resulting rates remain far too low for practical end-to-end entanglement distribution. By comparison, without retrieval decay, the same capacity change increases the rate by factors of $4.54$ and $4.69$ at 25 and 32 dB, respectively. Increasing capacity reduces blocking and the associated waiting, allowing more photons to survive retrieval. At 32 dB per arm, the combined penalty from false heralds and finite retrieval lifetime remains severe: even at $\Tloss=100$ s, the detected rate for $d=10^{-3}$ remains far below its no-decay value.
\section{Discussion}

In satellite repeater proposals where entangled photons are distributed from remote sources to quantum memories~\cite{Boone2015,Gundogan2021,Liorni2021, Dawar2026, Ji2026}, the receiver must decide which arrivals to store using information that may itself be unreliable. False heralds reserve memory modes and can cause the controller to attempt swaps on empty memories. At 32 dB per arm, the end-to-end rate decreases by nearly five orders of magnitude for $d=10^{-3}$, even with unlimited memory capacity and no retrieval decay.

In the cavity-based nondestructive qubit detector demonstrated by Niemietz et al., the herald probability conditioned on a photon at the input was $(45\pm2)\%$, the photon survival probability was $(31\pm1)\%$, and the false herald probability for vacuum input was $(3.3\pm0.2)\%$~\cite{Niemietz2021}. By comparison, Eq.~\eqref{eq:local} gives $d\lesssim7.0\times10^{-7}$ for $90\%$ of local heralds to correspond to genuine arrivals at 32 dB per arm with $\mu=0.02$ and $q=0.50$. Reducing false heralds while maintaining high efficiency and photon survival at the required trial rate remains a major experimental challenge.

Figures~\ref{fig:capacity}c,d illustrate a further advantage of near-deterministic entangled photon-pair sources. For a given pair rate, fewer arrival slots need to be interrogated, reducing the occurrence of false heralds and consequently both the memory demand and the rate penalty. In teleportation-based QND schemes, the availability of ancillary photon pairs introduces further constraints, since these resources must be prepared for the corresponding arrival trials and may themselves require storage~\cite{Nunn2013}.

Once an elementary link has been established, the stored photons must still survive until neighbouring links are ready for swapping. Increasing the available capacity can reduce blocking and shorten some of these waits, but the remaining storage time depends on link preparation times and classical communication delays. Retrieval loss reduces the probability of recovering the photons, while dephasing affects the quantum state conditional on recovery. We treat these processes separately, with false QND heralds corresponding to vacuum. If an imperfect interface instead leaves unwanted excitations or introduces noise during storage, the conditional output state must also be included in the subsequent swapping calculation.

Our controller retains the first confirmed link in each branch and rebuilds the affected segment after a failed swap. A controller that keeps several confirmed links, selects among them according to their storage times or introduces suitable storage deadlines could avoid some unnecessary preparation and waiting. Architectures based on locally generated memory--photon entanglement involve different heralding and swapping processes~\cite{Dominguez2026,Dawar2026}.

As satellite positions change, so do the optical losses, communication delays and periods during which neighbouring links are available~\cite{Wallnofer2022,Yehia2024,Meister2025,Paterson2026,Ceran2026}. Applying the present framework to these conditions would allow memory requirements to be evaluated over complete satellite passes.

\section{Methods}

Herald statistics and the capacity bound are analytic. For rate and fidelity, we propagate the probability density $f$ of the preparation time and four weighted densities $h_L,h_R,x,c$: left and right photon availability, joint availability and Bell coherence. Monte Carlo samples memory allocation, link preparation and waiting times; the analytical bound and two-link limit need no sampling.
\par

\subsection{Elementary input and memory states}
\label{sec:states}

If source $i$ emits a photon pair, the probability of obtaining a herald at receiver $(i,x)$ is $a_{i,x}=p_{i,x}q_{i,x}+(1-p_{i,x})d_{i,x}$. For source $i$, we obtain the probability of matching heralds, their rate before blocking, and the conditional probabilities that both inputs or the left input were genuine:

\begin{align}
P_i&=\mu_i a_{i,L}a_{i,R}+(1-\mu_i)d_{i,L}d_{i,R},\label{eq:joint}\\
r_i&=R_{\mathrm{mode},i}P_i,\qquad
\xi_i=\frac{\mu_i p_{i,L}p_{i,R}q_{i,L}q_{i,R}}{P_i},\label{eq:pi}\\
\rho^{\mathrm{pair}}_{i,L}&=\frac{\mu_i p_{i,L}q_{i,L}a_{i,R}}{P_i}.
\label{eq:marginal}
\end{align}

Exchange $L,R$ for the right marginal. Since both photons originate from the same pair, $\xi_i$ is not generally the product of the conditional probabilities at the two receivers. These probabilities refer to photons at the input of the heralding interface.

After a genuine herald, the probability of retrieving a photon from memory $(i,x)$ after storage time $t$ is $s_{i,x}\eta_{0,i,x}\exp[-t/T_{\mathrm{loss},i,x}]$. Here $s$ is survival after an accepted herald and $\eta_0$ is the efficiency of writing and reading the memory at zero storage time. In spin-wave ensemble memories, the photon is mapped onto a collective coherence between long-lived ground states. Dephasing of this spin wave can lower the phase-matched retrieval efficiency~\cite{Gundogan2013,Ma2021,Gundogan2024}, an effect we include in $T_{\mathrm{loss},i,x}$ alongside population decay and other retrieval losses. The factor $\exp[-t/T_{2,i,x}]$ instead describes loss of coherence between the logical-qubit basis states: for polarization encoding, the relative $H$--$V$ coherence. We model it separately from spin-wave decay because reduced retrieval efficiency need not degrade the conditional polarization state if both components are affected identically~\cite{Clausen2012}. Here $T_{\mathrm{loss},i,x}$ describes decay of recovery probability (intensity), not field amplitude. We assume state-independent erasure and independent logical-qubit dephasing. An unsuccessful write is not detected by the controller, and the corresponding memory mode remains allocated until readout or release. For each simulated sequence of link preparations and swaps, we calculate the probability of retrieving and detecting the final photons.

Let $f_i(t)$ be the probability density of the elementary-link preparation time, including confirmation. If endpoint $(i,x)$ has fixed storage age $\theta_{i,x}$ when the link is ready, its recovery probability is $v_{i,x}=s_{i,x}\eta_{0,i,x}\exp[-\theta_{i,x}/T_{\mathrm{loss},i,x}]$. Weighting this density by the availability of each endpoint, both endpoints, and their Bell coherence gives

\begin{align}
h_{i,x}(t)&=\rho^{\mathrm{pair}}_{i,x}v_{i,x}f_i(t),\nonumber\\
x_i(t)&=\xi_i v_{i,L}v_{i,R}f_i(t),\label{eq:leafmarks}\\
c_i(t)&=e^{-\theta_{i,L}/T_{2,i,L}-\theta_{i,R}/T_{2,i,R}}x_i(t).\nonumber
\end{align}

With aligned arrivals and a common delay, $\theta_{i,x}=\tau_i$. In the Poisson model without a capacity limit, $f_i(t)=r_i e^{-r_i(t-\tau_i)}$ for $t\ge\tau_i$. Clocked trials give a shifted geometric law. Unequal photon propagation times change the storage times of the two photons and the time at which the link is confirmed.

\subsection{Admission and the capacity bound}
\label{sec:admission}

In the Poisson approximation, heralds only on the left, only on the right, and at both receivers arrive at rates $\lambda_{i,L}-r_i$, $\lambda_{i,R}-r_i$ and $r_i$. We retain individual release times and sample the next event that can change the admission state. When the memory banks are full, the simulation skips heralds that cannot change their allocation. When only one receiver has space, a herald can still allocate a mode there; a trial with heralds at both receivers is selected only when both have space. The event-driven sampler is exact for Poisson arrivals of heralds and fixed confirmation times. An admitted unmatched trial holds its mode for $\tau_{i,x}$, and joint selection requires a free mode at each receiver. The sampler stops at the first jointly admitted arrival and adds the confirmation delay; fixed delays prevent a later trial from overtaking it. Selected receivers cease loading, and resets release all their modes. Every elementary preparation starts with all modes available. Our stationary admission rule treats genuine and false heralds identically. The probability that an incoming herald corresponds to a genuine photon is independent of the previous memory allocations, and Eqs.~\eqref{eq:pi}--\eqref{eq:marginal} remain valid.

Blocking depends on individual mode release times at both receivers as well as the mean number of memory requests $M_{\mathrm{off}}=\lambda\tau$.

For an observation interval $T_{\mathrm{obs}}$, we compare two repeaters exposed to identical sequences of heralds, one with finite memory capacity and the other with unlimited capacity. Let $M_{\mathrm{off},i,x}=\lambda_{i,x}\tau_{i,x}$ and define $Q_C(M)=\Pr\{\operatorname{Pois}(M)\ge C\}$, the probability of at least $C$ potential heralds for a Poisson variable of mean $M$. Counting arrivals preceded by at least $C$ potential heralds within their hold interval yields
\begin{equation}
\begin{split}
&\Pr\{\text{selection histories differ by }T_{\mathrm{obs}}\}\\
&\hspace{1em}\le T_{\mathrm{obs}}\sum_{i,x}\lambda_{i,x}Q_{C_{i,x}}(M_{\mathrm{off},i,x}).
\end{split}
\label{eq:certificate}
\end{equation}
For identical receivers and a chosen upper bound $\epsilon$ on this probability, the sufficient capacity plotted in Fig.~\ref{fig:capacity} is
\begin{equation}
C_{\rm cert}=\min\{C:2^{n+1}\lambda T_{\mathrm{obs}}Q_C(M_{\mathrm{off}})\le\epsilon\}.
\label{eq:ccert}
\end{equation}
Equation~\eqref{eq:ccert} bounds the probability that finite capacity changes link selection over $T_{\mathrm{obs}}$. Surplus reservations made after the selected trial are released. Mean preparation times, completion probabilities and fidelity require separate calculations. The proof and a conservative exponential tail are in Supplementary Note~1.

\subsection{Joining and rebuilding unequal segments}
\label{sec:recursion}

Segment $(k,j)$ joins $(k-1,2j-1)$ and $(k-1,2j)$. We start both child segments together and include notification to both endpoints in their preparation times. If the swap fails, both constituent links must be prepared again. At join $S$, $\sigma_S$ includes notification and the time allowed to rearm the segment. We use $\sigma_k=2^{k-1}\tau_c$ in the figures. The benchmark values $\tau=\tau_c=6$ ms represent an illustrative one-way classical path of about $1800$ km at $c$. Elementary confirmation exchanges herald records and admission decisions; swap notifications convey Bell measurement outcomes, and waiting for them before proceeding is part of our controller policy.

For an accepted segment, $f_S$ is the probability density of its preparation time, including notification. The densities $h_{S,L}$, $h_{S,R}$ and $x_S$ weight the same histories by the availability of the left endpoint, the right endpoint and both endpoints, respectively; $c_S$ also includes the Bell coherence. The densities for the four possible endpoint occupancy states are $f_S-h_{S,L}-h_{S,R}+x_S$, $h_{S,L}-x_S$, $h_{S,R}-x_S$ and $x_S$, all nonnegative, with $0\le c_S\le x_S$. For a particular sampled child history, we use the same symbols without a time argument for conditional probabilities.

For children $A,B$ ready at $t_A,t_B$, set $t=\max(t_A,t_B)$ and $\delta_Q=t-t_Q$. With intrinsic Bell success probability $b_S$ and inner detector efficiencies $\eta_{d,A_R},\eta_{d,B_L}$, the acceptance probability is
\begin{equation}
\begin{split}
s_S={}&b_S\eta_{d,A_R}\eta_{d,B_L}h_{A,R}h_{B,L}\\
&\times e^{-\delta_A/T_{\mathrm{loss},AR}-\delta_B/T_{\mathrm{loss},BL}}.
\end{split}
\label{eq:swapsuccess}
\end{equation}
Only the two inner photons enter this Bell state measurement. Conditional on success, the endpoint probabilities after notification are
\begin{align}
h'_{S,L}&=\frac{x_A}{h_{A,R}}e^{-(\delta_A+\sigma_S)/T_{\mathrm{loss},AL}},\nonumber\\
h'_{S,R}&=\frac{x_B}{h_{B,L}}e^{-(\delta_B+\sigma_S)/T_{\mathrm{loss},BR}},\qquad
x'_S=h'_{S,L}h'_{S,R}.
\label{eq:pathmarks}
\end{align}
Each ratio gives the probability that the outer endpoint is available after conditioning on detection of the inner photon. The coherence is
\begin{align}
c'_S={}&\frac{c_Ac_B}{h_{A,R}h_{B,L}}
 e^{-(\delta_A+\sigma_S)/T_{\mathrm{loss},AL}-(\delta_B+\sigma_S)/T_{\mathrm{loss},BR}}\nonumber\\
&\times\prod_{Q\in\{A,B\}} e^{-\delta_Q/T_{2,QL}-\delta_Q/T_{2,QR}}\nonumber\\
&\times e^{-\sigma_S/T_{2,AL}-\sigma_S/T_{2,BR}}.
\label{eq:pathcoherence}
\end{align}
Inner photons dephase until they are measured at the BSM. Only the two outer photons remain stored during notification. Averaging these updates over independent child histories gives the density $S_S$ of successful attempts and the corresponding weighted densities $H_{S,x},X_S,C_S$. With total attempt density $G_S$ and failure density $L_S=G_S-S_S$, retries obey
\begin{align}
f_S&=S_S+L_S*f_S,\qquad h_{S,x}=H_{S,x}+L_S*h_{S,x},\nonumber\\
x_S&=X_S+L_S*x_S,\qquad c_S=C_S+L_S*c_S,
\label{eq:renewal}
\end{align}
where $*$ denotes convolution in elapsed time. For $a_S=\int S_S(t)\dd t$ and $D_S=\max(T_A,T_B)+\sigma_S$, reset after failure gives $\E[T_S]=\E[D_S]/a_S$ even when duration and success are correlated. The recursion also requires the preparation-time distributions and endpoint probabilities of the child segments to calculate $\E[D_S]$ and $a_S$. We retain these distributions at each nesting level. The continuous-time derivation for unequal children is given in Supplementary Note~2. With the appropriate notification times, the same recursion can be used for unbalanced swapping trees, for example a six-link repeater ($m=2^2+2$) formed by joining a four-link segment and a two-link segment.

After the final BSM and its classical notification, the two outermost memories are read out and the retrieved photons are detected:
\begin{align}
R_n&=\eta_{d,L}\eta_{d,R}\frac{\int x_n(t)\dd t}{\E[T_n]}
=\eta_{d,L}\eta_{d,R}\frac{\int X_n(t)\dd t}{\E[D_n]},\label{eq:rate}\\
F_n&=\frac12\left[1+\frac{\int c_n(t)\dd t}{\int x_n(t)\dd t}\right].
\label{eq:fidelity}
\end{align}
The rate $R_n$ includes only successful final swaps with detection of both endpoint photons, and $F_n$ is the Bell state fidelity conditioned on those detections. We average over storage histories before forming these ratios. Photons stored for longer times are less likely to be retrieved. Consequently, the conditional fidelity also depends on \(T_{\mathrm{loss}}\). For a common $T_2$, we record the sum $A$ of storage times of the photons contributing to the successful history, with $c=xe^{-A/T_2}$. A join updates $A'=A_A+A_B+2(\delta_A+\delta_B)+2\sigma_S$. The sum $A$ contains only photons from the successful history. Repeated attempts increase the time for which an already established neighbouring segment must remain stored.

\subsection{Parameters and numerical evaluation}

Table~\ref{tab:parameters} gives the parameters for the four-link rate calculations. The numerical scans use Poisson elementary arrivals. Supplementary Note~3 gives the discrete-time calculation. A complete batch regenerates its elementary preparation pool and its samples of successfully prepared level-1 segments. For the final swap, we average the conditional detection probability and the duration of a swapping attempt over all distinct pairs of sampled segments, as in Eq.~\eqref{eq:rate}. Internal joins draw distinct indices from the same empirical pool. Complete batches are the independent units for uncertainty estimates. For Fig.~\ref{fig:finite}, each finite-capacity point and each independent unlimited-capacity reference uses 2000 elementary preparation samples and 10000 accepted level-1 segment samples in each of five batches. With $\Tloss=T_2=\infty$, the probability of a successful first-level swap is independent of the preparation times. We therefore sample the geometric number of attempts and sum their durations directly or using multinomial counts over the distinct-pair duration weights, preserving the retry-time distribution of the empirical pool.

The sampler uses exact state-dependent admission thinning and conditional acceptance at internal joins. For a finite child pool, it sums the durations of independent failed attempts before an accepted attempt, retaining their effect on any waiting sibling. Runs reaching computational limits are aborted without treating them as physical failures. The kernels in Supplementary Note~2 also permit deterministic integration given the elementary-link preparation-time distributions, including those obtained from the admission model for finite capacity. The simulations evaluate the renewal equation~\eqref{eq:renewal} without separately integrating the time distributions. Supplementary Note~5 gives the implementation checks and comparisons using different simulation sample pools.

\subsection{Statistics and reproducibility}

Means and standard errors are calculated across independent simulation batches. In Fig.~\ref{fig:finite}, the shaded intervals are $\hat y\pm z\,\mathrm{SE}(\hat y)$, where $\hat y$ is the rate or normalized rate and $z=1.645$ for nominal $90\%$ coverage. They use a normal approximation and are pointwise, not simultaneous confidence bands for a whole curve. The bars in Fig.~\ref{fig:phase} span two standard errors; tabulated uncertainties are one standard error. The squares in Fig.~\ref{fig:finite} identify crossings of the estimated means; the five-batch intervals quantify sampling variability but do not establish convergence with increasing pool size. Figures~\ref{fig:finite} and \ref{fig:phase} both use $N_{\mathrm{leaf}}=2000$ elementary samples and $N_{\mathrm{child}}=10000$ accepted level-1 histories per batch, with $N_{\mathrm{batch}}=5$ independent simulation batches. For a rate divided by an independent reference, we use first-order propagation of numerator and denominator uncertainties. Points sharing a reference are correlated.

Supplementary Note~5 gives the sampling procedure, independent numerical checks and the larger-sample 25 dB benchmark used to choose the fixed capacities in Fig.~\ref{fig:phase}. For Fig.~\ref{fig:finite}, all six unlimited-capacity estimates agree with an independent continuous-time renewal calculation to within $1.6\%$. We use the same renewal calculation for Fig.~\ref{fig:capacity}d, assuming unlimited memory capacity and $\Tloss=\infty$. The trial rate $R_{\mathrm{mode}}=R_s/\mu$ is varied while keeping $R_s$, $q$ and $d$ fixed along each curve.

\subsection{Source and receiver characterization}

Teleportation-based QND detection requires a local entangled photon pair~\cite{Kok2002,Peng2026}. One ancillary photon enters a Bell state measurement with the incoming signal. Success heralds arrival and transfers the qubit to the second ancillary photon, which can be routed to memory. The intrinsic $50\%$ Bell success probability is conditional on the auxiliary pair being present; the overall heralding throughput also depends on its availability. Other ancillary photon numbers can produce accepted patterns without the intended output. Supplementary Note~4 gives the response model and an example with one photon pair.

Preparing resources in advance can improve availability, but we must include the associated storage, modes and losses~\cite{Nunn2013}. If both receivers enable trials only when their ancillary pairs are ready, joint resource availability limits the trial rate; the herald probabilities are then conditional on these enabled trials and must not include that availability again. If the receivers operate independently, one-sided heralds can also allocate memory and must be counted in the local herald statistics, rather than reducing the trial rate by joint availability alone. The benchmark $q=0.50$ specifies an assumed receiver response at the stated trial rate without explicitly modelling the ancillary source.

Single-photon and heralded atom--photon sources change what is known at preparation~\cite{Sangouard2007,Chiarella2025}, while cavity-assisted photon scattering (CAPS) can provide the herald through its cavity interaction without consuming a photonic ancillary pair for each trial~\cite{Kikura2026}. CAPS gives a reflected photon a phase that depends on the atomic state, with suitable preparation and readout it can provide nondestructive photon detection or heralded transfer of the photonic qubit to the atom, which then serves as the memory~\cite{Niemietz2021,Kalb2015}. For CAPS, the cavity scattering itself can be passive and the trial rate relevant here is set by how the atomic preparation, readout and reset distinguish successive arrivals, and need not be the source clock. The herald probabilities must be measured at the operating trial rate. Loss during state transfer using CAPS is counted once within the product of $s$ and the memory efficiency~\cite{Reiserer2013,Niemietz2021,Kalb2015}.

For arrival-heralding interfaces that employ photodetector readout, a detector dark count rate $D$ gives probability $1-e^{-D\delta t}$ in a gated window $\delta t$; the full circuit decides which patterns count as a herald. Dark counts in the readout of the arrival herald can contribute to $d$; false clicks in swapping and final detection are excluded. The probability $d$ characterises the response of the complete heralding interface to vacuum and need not equal the dark-count probability of an individual detector. It can be measured by blocking the signal input while keeping the heralding interface under its normal operating conditions~\cite{Niemietz2021}. Our calculations set false outputs to vacuum and omit emission of multiple source pairs. Supplementary Note~4 gives the ancillary response, an example of selection among photon-number sectors~\cite{Krovi2016}, and an extension of the model to false heralds that leave an unwanted photon or excitation.
\section*{Acknowledgements}

M.G. acknowledges support from the Einstein Foundation Berlin through an Independent Researcher Grant. J.S. acknowledges Horizon Europe Marie Sk{\l}odowska-Curie Fellowship (Project number: 101211639). P.M.L. acknowledges support from UK Research and Innovation (Future Leaders Fellowship, Grant Reference MR/V023845/1),  the QuantERA II Programme that has received funding from the EU’s H2020 research and innovation programme under the GA No 101017733 (EQSOTIC). JSS, PML, and DO acknowledge support from the EPSRC-funded hubs in Quantum Communications (EP/T001011/1), and Integrated Quantum Networks (EP/Z533208/1). We acknowledge support of the EPSRC International Network in Space Quantum Technologies (EP/W027011/1). This work was funded by the European Space Agency under contracts 12481/24/NL/LF and 4000148330/25/NL/FGL/lf. This work has also been supported by QuantERA AL FreSQO, by EPSRC (UK), BMFTR (Germany), MUR (Italy), TÜBİTAK (Türkiye), and co-funded by the European Commission.

\section*{Author contributions}

 M.G. and D.K.L.O. conceived and designed the study. M.G. and A.A. performed the calculations, with input from  J.S.S., P.M.L. M.K. and D.K.L.O. M.G. and D.K.L.O. drafted the manuscript, with contributions from the other authors. All authors reviewed and approved the final manuscript.

\section*{Use of AI tools}

AI tools (ChatGPT Astra and Codex) were used to assist with manuscript editing and computational code development. The authors conceived and directed the study, reviewed all AI-assisted contributions, and take full responsibility for the scientific content, results and conclusions.
\section*{Competing interests}

The authors declare no competing interests.

\bibliographystyle{naturemag}
\bibliography{references}
\end{document}


\begin{center}
{\Large\bfseries Supplementary Information\par}
\vspace{7pt}
{\large\bfseries Quantum repeater false heralds: high-loss channel impacts\par}
\vspace{9pt}
Arash Ahmadi\textsuperscript{1}, Jasminder S. Sidhu\textsuperscript{2,3}, Patrick M. Ledingham\textsuperscript{4},\\[2pt]
Markus Krutzik\textsuperscript{1,5}, Daniel K. L. Oi\textsuperscript{6,*} and Mustafa G\"undo\u{g}an\textsuperscript{1,*}
\par\vspace{6pt}
{\small
\textsuperscript{1}Institut f\"ur Physik and Center for the Science of Materials Berlin (CSMB), Humboldt-Universit\"at zu Berlin, 12489 Berlin, Germany\par
\textsuperscript{2}Dahlem Center for Complex Quantum Systems, Freie Universit\"at Berlin, 14195 Berlin, Germany\par
\textsuperscript{3}School of Mathematical and Physical Sciences, University of Sheffield, Sheffield, S3 7RH, United Kingdom\par
\textsuperscript{4}Optoelectronics Research Centre, University of Southampton, University Road, Southampton SO17 1BJ, UK\par
\textsuperscript{5}Ferdinand-Braun-Institut, Gustav-Kirchhoff-Str. 4, 12489 Berlin, Germany\par
\textsuperscript{6}SUPA Department of Physics, University of Strathclyde, Glasgow, United Kingdom\par}
\vspace{3pt}
{\small\textsuperscript{*}Correspondence: \href{mailto:daniel.oi@strath.ac.uk}{daniel.oi@strath.ac.uk} and \href{mailto:mustafa.guendogan@physik.hu-berlin.de}{mustafa.guendogan@physik.hu-berlin.de}\par}
\end{center}
\section{Derivation of the memory capacity bound}
\label{app:bound}
\subsection*{Herald reliability}
At receiver $(i,x)$, let $\rho_\star$ be the desired probability that a herald corresponds to an arriving photon. From Eq.~(2) of the main text,
\begin{equation}
d_{i,x}\le\frac{1-\rho_\star}{\rho_\star}\frac{\mu_i p_{i,x}q_{i,x}}{1-\mu_i p_{i,x}}.
\label{eq:localreq}
\end{equation}
At 32 dB per arm, $\mu=0.02$, $q=0.50$ and $\rho_\star=0.90$ give $d\lesssim7.0\times10^{-7}$, before memory losses or swapping.

\subsection*{Probability that finite capacity changes link selection}
Couple a finite-capacity repeater and an unlimited-capacity repeater to the same potential Poisson herald processes, of rates $\lambda_{i,x}$, including arrivals during periods when loading is stopped. Before joint selection, every occupied mode at receiver $(i,x)$ corresponds to a herald in the preceding confirmation interval $\tau_{i,x}$. At a potential arrival, the number of earlier potential heralds in that interval is Poisson with mean $M_{\mathrm{off},i,x}=\lambda_{i,x}\tau_{i,x}$. Resets and releases can only reduce the occupied count. Hence the expected number of arrivals preceded by at least $C_{i,x}$ potential heralds over $T_{\mathrm{obs}}$ is at most $\lambda_{i,x}T_{\mathrm{obs}}Q_{C_{i,x}}(M_{\mathrm{off},i,x})$, where $Q_C(M)=\Pr\{\operatorname{Pois}(M)\ge C\}$. Markov's inequality and a union bound over the $2m$ receivers give
\begin{equation}
\Pr\{\text{selection histories differ by }T_{\mathrm{obs}}\}\le T_{\mathrm{obs}}\sum_{i,x}\lambda_{i,x}Q_{C_{i,x}}(M_{\mathrm{off},i,x}).
\end{equation}
This is Eq.~(10) of the main text. The bound requires no independence between the receivers' herald processes. Fixed confirmation times prevent later jointly admitted trials from overtaking earlier ones. It also applies across resets to empty memories under the common potential herald processes.

For identical receivers, $m=2^n$ and a prescribed upper probability $\epsilon$, the sufficient capacity is
\begin{equation}
C_{\mathrm{cert}}=\min\{C\in\mathbb N:2^{n+1}\lambda T_{\mathrm{obs}}Q_C(M_{\mathrm{off}})\le\epsilon\},
\end{equation}
as in Eq.~(11). For $C>M_{\mathrm{off}}$, the Poisson tail also satisfies
\begin{equation}
Q_C(M_{\mathrm{off}})\le\exp[-C\ln(C/M_{\mathrm{off}})+C-M_{\mathrm{off}}].
\end{equation}
Figure~3 of the main text uses the Poisson tail itself. For eight links, $T_{\mathrm{obs}}=1$ s, $\epsilon=0.01$, $R_s=20$ MHz, 25 dB per arm, $q=0.50$ and $\tau=6$ ms, the sufficient capacities are 271, 343, 957 and 6675 for $(\mu,d)=(0.02,0),(0.02,10^{-5}),(0.002,10^{-5}),(0.02,10^{-3})$, respectively. This bound concerns changes in link selection over a finite interval, not the relative change in mean preparation time; $C_{90}(\mathcal L,d)$ is determined separately from the simulations.

\section{Joining and rebuilding unequal segments}
\label{app:kernels}
For a segment $S$ joining neighbours $A$ and $B$, use the preparation-time and weighted densities $f,h,x,c$ defined in the main Methods. Endpoint availability includes write and read efficiencies. Define the loss and dephasing rates $\gamma_{Q,x}=1/T_{\mathrm{loss},Qx}$ and $\kappa_{Q,x}=1/T_{2,Qx}$, and $\beta_S=b_S\eta_{d,A_R}\eta_{d,B_L}$. For a density or weighted density $v$, let
\begin{equation}
J_z[v](t)=\int_0^t v(u)e^{-z(t-u)}\dd u,\qquad
B_Q(t)=\int_0^t f_Q(u)\dd u.
\end{equation}
Here $B_Q(t)$ is the readiness probability and $J_z[v](t)$ includes decay during the extra wait $t-u$. Let $t$ be the later preparation time, $\Gamma_Q=\gamma_{Q,L}+\gamma_{Q,R}$ and $\Omega_Q=\kappa_{Q,L}+\kappa_{Q,R}$. The attempt ends at $t+\sigma_S$. Its duration and accepted Bell herald densities are
\begin{align}
G_S(t+\sigma_S)&=f_A(t)B_B(t)+f_B(t)B_A(t),\\
S_S(t+\sigma_S)&=\beta_S\{h_{B,L}(t)J_{\gamma_{A,R}}[h_{A,R}](t)\nonumber\\
&\hspace{18mm}+h_{A,R}(t)J_{\gamma_{B,L}}[h_{B,L}](t)\}.
\label{eq:kernelS}
\end{align}
The two terms correspond to the two preparation orders (ties have zero probability for continuous distributions). To retain the left endpoint, both photons of $A$ and the inner photon of $B$ must be available:
\begin{align}
H_{S,L}(t+\sigma_S)=\beta_S e^{-\gamma_{A,L}\sigma_S}
\{&h_{B,L}(t)J_{\Gamma_A}[x_A](t)\nonumber\\
+&x_A(t)J_{\gamma_{B,L}}[h_{B,L}](t)\},
\end{align}
The right endpoint is obtained analogously:
\begin{align}
H_{S,R}(t+\sigma_S)=\beta_S e^{-\gamma_{B,R}\sigma_S}
\{&x_B(t)J_{\gamma_{A,R}}[h_{A,R}](t)\nonumber\\
+&h_{A,R}(t)J_{\Gamma_B}[x_B](t)\}.
\end{align}
Joint availability requires both photons of each segment at the swap, followed by survival of the outer photons during notification:
\begin{align}
X_S(t+\sigma_S)=\beta_S e^{-(\gamma_{A,L}+\gamma_{B,R})\sigma_S}
\{&x_B(t)J_{\Gamma_A}[x_A](t)\nonumber\\
+&x_A(t)J_{\Gamma_B}[x_B](t)\}.
\end{align}
Including logical-qubit dephasing gives
\begin{align}
C_S(t+\sigma_S)={}&\beta_S
 e^{-(\gamma_{A,L}+\gamma_{B,R}+\kappa_{A,L}+\kappa_{B,R})\sigma_S}\nonumber\\
&\times\Bigl\{c_B(t)J_{\Gamma_A+\Omega_A}[c_A](t)\nonumber\\
&\hspace{2.1em}+c_A(t)J_{\Gamma_B+\Omega_B}[c_B](t)\Bigr\}.
\label{eq:kernelC}
\end{align}
Only the outer photons survive to dephase during notification; the densities already include storage and retries before the children become ready. For failed BSMs the two constituent segments are rebuilt. Laplace transforming Eq.~(15) gives
\begin{equation}
\widetilde f_S=\frac{\widetilde S_S}{1-\widetilde L_S},\quad
\widetilde x_S=\frac{\widetilde X_S}{1-\widetilde L_S},\quad
\widetilde c_S=\frac{\widetilde C_S}{1-\widetilde L_S}.
\end{equation}
The denominator accounts for failed attempts and the numerator for the final successful attempt. For clocked sources, average Eqs.~(12)--(14) of the main text over the joint preparation-time distribution, counting ties once with zero additional waits.

\section{Two-link rates and storage times}
\label{app:twolink}
Consider two identical elementary links without blocking, with common retrieval lifetime, logical-qubit coherence time and efficiencies. Let $r=R_{\mathrm{mode}}P$ be the total rate of matching heralds, and let $\xi$ be the probability that both inputs were genuine conditioned on matching heralds, as in Eq.~(7). With $A_0=4\tau+2\sigma_1$, the continuous-time rate and conditional Bell fidelity are
\begin{align}
R_1&=\frac{b(\ed\eta_0\sq)^4\xi^2e^{-A_0/\Tloss}}
{\tau+\sigma_1+3/(2r)}\frac{r}{r+2/\Tloss},\label{eq:twoR}\\
F_1&=\frac12\left[1+e^{-A_0/T_2}
\frac{r+2/\Tloss}{r+2/\Tloss+2/T_2}\right].\label{eq:twoF}
\end{align}
Here $r$ includes false confirmations; $\Tloss$ describes retrieval loss, and $T_2$ logical-qubit dephasing. A detected record requires recovery and detection of all four photons.

For independent exponential waiting times $U_L,U_R$ of rate $r$ before confirmation,
\begin{equation}
\E[\max(U_L,U_R)]=\frac{3}{2r},\qquad
\E[e^{-z|U_L-U_R|}]=\frac{r}{r+z}.
\end{equation}
For total storage time $A=4\tau+2\sigma_1+2|U_L-U_R|$, the detection probability is $b(\ed\eta_0\sq)^4\xi^2e^{-A/\Tloss}$ and the Bell coherence factor is $e^{-A/T_2}$. Averaging the detection probability and dividing by the mean attempt duration gives Eq.~\eqref{eq:twoR}; weighting the coherence by the same probability gives Eq.~\eqref{eq:twoF}. Replacing the waiting gap by its mean would give $e^{-z/r}$ rather than the exact transform $r/(r+z)$.

At fixed pair rate and $q$, let $r_d=r(d)$ and $r_0=r(0)$. Without blocking, $r_d\xi=r_0$, so
\begin{equation}
\frac{R_1(d)}{R_1(0)}=
\frac{(r_0+2/\Tloss)[(\tau+\sigma_1)r_0+3/2]}
{(r_d+2/\Tloss)[(\tau+\sigma_1)r_d+3/2]}.
\end{equation}
Both denominator factors increase with $d$: the detected rate decreases even as the apparent confirmation rate increases.

\subsection*{Pulsed sources}
For one independently tested channel per link, $f_{\mathrm{rep}}=R_{\mathrm{mode}}$. Let $G_L,G_R\ge1$ be independent geometric indices of the first matching heralds with probability $P$ (Eq.~(6) of the main text). Then
\begin{align}
\E[\max(G_L,G_R)]&=\frac{3-2P}{P(2-P)},\nonumber\\
\mathcal G_P(z)&=\E[e^{-z|G_L-G_R|/f_{\mathrm{rep}}}]\nonumber\\
&=\frac{P}{2-P}\frac{1+(1-P)e^{-z/f_{\mathrm{rep}}}}{1-(1-P)e^{-z/f_{\mathrm{rep}}}}.
\label{eq:clock}
\end{align}
For symmetric two-link endpoints without blocking, $A_0=4\tau+2\sigma_1$ and
\begin{align}
R_1&=\frac{b(\ed\eta_0\sq)^4\xi^2e^{-A_0/\Tloss}
\mathcal G_P(2/\Tloss)}{\tau+\sigma_1+\dfrac{3-2P}{f_{\mathrm{rep}}P(2-P)}},\nonumber\\
F_1&=\frac12\left[1+e^{-A_0/T_2}
\frac{\mathcal G_P(2/\Tloss+2/T_2)}{\mathcal G_P(2/\Tloss)}\right].
\label{eq:clockRF}
\end{align}
The numerical calculations use the Poisson approximation to these pulsed statistics.

\subsection*{Minimum storage times}
Elementary confirmation and swap notifications impose a lower bound on the total storage time of the photons contributing to a successful record:
\begin{equation}
A_{\min,n}=2^{n+1}\tau+\sum_{k=1}^n2^{n-k}(2\sigma_k)
=2^n(2\tau+n\tau_c).
\end{equation}
For equal elementary lengths $L_0=L/2^n$ and $\tau=\tau_c=L_0/c$, this is $(n+2)L/c$. With independent pure dephasing, a target conditional fidelity $1/2<F_\star<1$ requires $T_2\ge A_{\min,n}/[-\ln(2F_\star-1)]$; additional waits generally require longer coherence times.

For an outermost photon the compulsory signalling time is
\begin{equation}
t_{\rm sig,n}=\tau+\sum_{k=1}^n\sigma_k=\frac{L}{c},
\qquad t_{\rm end}=t_{\rm sig,n}+\sum_{k=1}^n\delta_k,
\end{equation}
Here $t_{\rm sig,n}$ is the signalling lower bound~\cite{Boone2015}, and $\delta_k$ is the additional wait for the neighbouring segment at level $k$. For the 6-ms elementary delays, the minimum endpoint storage times are 12, 24 and 48 ms at $n=1,2,3$. Even the two-link model has $\Pr(|U_L-U_R|>w)=e^{-rw}$. Storage cutoffs and alternative swapping policies can reduce these waits at the cost of discarding some links~\cite{Santra2019,Rozpedek2018,Shchukin2022}.

\section{Photon-pair sources and false herald output states}
\label{app:source}
Increasing the pair generation probability reduces the number of vacuum trials at fixed pair rate, but also increases the probability of emitting multiple pairs. Consider a thermal pair mode with mean pair number $\bar\mu$ and probabilities $P_j=\bar\mu^j/(1+\bar\mu)^{j+1}$. After equal transmission $p$ to two threshold detectors, the $j$-pair sector is selected with probability $[1-(1-p)^j]^2$. The fraction of selected events originating from at least two pairs is
\begin{equation}
\begin{split}
f_{\ge2}&=1-\frac{P_1p^2}{\sum_{j\ge1}P_j[1-(1-p)^j]^2}\\
&\longrightarrow 1-\frac1{(1+\bar\mu)^2(1+2\bar\mu)}
\end{split}
\end{equation}
as $p\to0$. At $\bar\mu=0.02$ and 50 dB joint loss, the exact fraction is about $7.56\%$. This is a selected photon-number fraction, not a Bell infidelity; predicting fidelity requires propagating the photon-number states through the actual heralding and swapping operations~\cite{Krovi2016}. Here $\bar\mu$ is a mean pair number, distinct from the single-pair probability $\mu$ in the main model.

\subsection*{Ancillary pairs in teleportation-based QND detection}
For a teleportation-based QND receiver~\cite{Kok2002,Peng2026}, let $a_j$ be the probability that the local ancillary source supplies $j$ photon pairs in the mode matched to the incoming signal. Let $c_j^{(z)}$ be the probability that the Bell-measurement pattern is accepted when the signal sector contains $z=0,1$ photons. The true and false herald probabilities are $q=\sum_j a_jc_j^{(1)}$ and $d=\sum_j a_jc_j^{(0)}$.

For a thermal ancillary mode with mean pair number 0.02, intrinsic Bell success probability $1/2$ and herald detector efficiency 0.9, the single-pair contribution is $[0.02/(1.02)^2](1/2)(0.9)^2\simeq0.0078$, before coupling and overlap losses. The benchmark $q=0.50$ instead specifies the complete receiver response. If both receivers enable trials only when ancillary resources are ready, joint availability limits $R_{\mathrm{mode}}$, and $q,d$ are conditional on enabled trials. Independent operation also allows one-sided heralds to reserve modes. Predicting a specific device requires its conditional output states in addition to the herald probabilities.

\subsection*{False heralds producing photons or excitations}
\label{app:instrument}
For non-vacuum false outputs, let $\Omega_S(t)$ be the unnormalised operator measure on the two endpoint spaces, including relevant excitation sectors. Its trace gives the preparation-time density. Write $\mathcal M_{Q,x}(\delta)$ for storage at endpoint $x$ and $\mathcal B_S^H$ for the accepted swap operation, including the measurement and outcome-dependent correction. For segments ready at $u,v$, apply the memory channels for $\delta_A=\max(u,v)-u$ and $\delta_B=\max(u,v)-v$, then $\mathcal B_S^H$ on the inner systems and notification storage on the outer systems. Average over $u,v$ at completion time $\max(u,v)+\sigma_S$ to obtain $\Omega_S^{\rm att}(t)$, with trace $S_S(t)$. For failures that reset to the same empty state,
\begin{equation}
\Omega_S=\Omega_S^{\rm att}+L_S*\Omega_S.
\end{equation}
Let $\mathcal D$ be the trace-decreasing map for final retrieval and selection of the endpoint state before destructive measurement, including acceptance, with target Bell state $|\Phi\rangle$. Assign retrieval efficiencies only once. Then
\begin{align}
R_n&=\frac{\int\operatorname{Tr}[\mathcal D(\Omega_n(t))]\dd t}{\E[T_n]},\\
F_n&=\frac{\int\langle\Phi|\mathcal D(\Omega_n(t))|\Phi\rangle\dd t}
{\int\operatorname{Tr}[\mathcal D(\Omega_n(t))]\dd t}.
\end{align}
These quantities require the physical maps in addition to $q,d$. A Bell-diagonal model suffices only for operations preserving that form; arbitrary unwanted excitations require the relevant full conditional state. Controllers retaining correlated failure states need additional information beyond the assumed reset rule.

\section{Numerical methods and verification}
\label{app:numerics}
Figures~2 and 4 use four links ($n=2$), 25 or 32 dB per arm and Table~I of the main text. The source trial rate is $10^9~\mathrm{s}^{-1}$, $\mu=0.02$, $q=0.50$, $\eta_0=\sq=0.80$, $\ed=0.90$, $b=0.50$ and $\tau=\tau_c=6$ ms, with $T_2=\infty$. The capacity scan uses $\Tloss=\infty$ and $d=0,10^{-4},10^{-3}$. The lifetime scan uses $(d,C)=(0,184),(10^{-3},184),(10^{-3},1800)$, 17 logarithmically spaced lifetimes from 0.05 to 100 s and independent no-decay references. The fixed capacities are taken from the larger-sample 25 dB benchmark below.

\subsection*{Memory allocation and swapping}
The Poisson rates of left-only, right-only and matching heralds are $\lambda_L-r$, $\lambda_R-r$ and $r$. For symmetric links, draw the first matching-herald time $u\sim\operatorname{Exp}(r)$. The one-sided herald counts in the preceding interval of length $\min(u,\tau)$ are independent Poisson variables of mean $(\lambda-r)\min(u,\tau)$. If both counts are below $C$, the matching trial can be admitted without sampling the earlier allocations. Otherwise, generate the one-sided arrivals conditional on those counts and follow individual allocations and releases, skipping subsequent events that cannot change either memory bank. Adding $\tau$ to the first jointly admitted arrival gives the elementary preparation time.

\subsection*{Sampling the preparation times}
Each batch uses $N_{\mathrm{leaf}}=2000$ elementary preparation samples and $N_{\mathrm{child}}=10000$ accepted level-1 segment samples. Child links are drawn from the same elementary pool, excluding identical indices. For sorted preparation times $t_1\le\cdots\le t_N$, a pair with later time $t_j$ takes $t_j+\sigma_1$.

Let $h$ and $x$ denote the probability of recovering a photon from one endpoint and both endpoints, respectively, at elementary-link confirmation (Eq.~(9)). Write $\gamma=1/\Tloss$ and $\beta=b\ed^2$. The probability of a successful first-level BSM for the pair $(i,j)$, $i<j$, is $s_{ij}=\beta h^2 e^{-\gamma(t_j-t_i)}$. Define
\begin{align}
w_j&=\frac{2(j-1)}{N(N-1)},\\
u_j&=\frac{2}{N(N-1)}\sum_{i<j}s_{ij},\qquad a_1=\sum_j u_j.
\end{align}
Successful and failed attempt durations have weights $u_j/a_1$ and $(w_j-u_j)/(1-a_1)$, respectively. Draw $K$ failures with probability $a_1(1-a_1)^K$ and sum their independently sampled durations (or use multinomial counts), followed by one successful duration. For the final successful attempt, sample the earlier index with weights proportional to $s_{ij}$. The joint endpoint retrieval probability after notification is $(x/h)^2\exp[-\gamma(t_j-t_i+2\sigma_1)]$ (Eq.~(13) of the main text). At $\gamma=0$, success is independent of duration.

For the final swap, write $T_j$ and $X_j$ for the preparation time and joint endpoint retrieval probability of accepted level-1 sample $j$. For $M=N_{\mathrm{child}}$ samples, Eq.~(16) gives the batch rate
\begin{equation}
\widehat R_2=\frac{b\ed^4 e^{-2\gamma\sigma_2}\sum_{i\ne j}X_iX_j e^{-2\gamma|T_i-T_j|}}{\sum_{i\ne j}[\max(T_i,T_j)+\sigma_2]}.
\label{eq:batchrate}
\end{equation}
The detector factor includes both final BSM photons and both endpoint photons. Sorted times and exponentially weighted partial sums evaluate the sums over all distinct indices, including ties in the preparation times. Shared segments make the pair terms statistically dependent; independent batches are the units for uncertainty estimation.

\subsection*{Sample sizes and uncertainty}
The capacity scan has 160 points (25, 30 and 25 capacities for each loss and the three values of $d$) and six independent unlimited-capacity references. The lifetime scan has 102 points and six independent no-decay references. Each uses five independent batches per point or reference (830 and 540 batches, respectively), implemented in Python with NumPy and Numba. The standard error (SE) is the sample standard deviation of batch rates divided by $\sqrt{5}$.

For a rate ratio $Q=R/R_{\mathrm{ref}}$ with independent estimates of numerator and reference, we use first-order error propagation,
\begin{equation}
\mathrm{SE}(Q)^2=\frac{\mathrm{SE}(R)^2}{R_{\mathrm{ref}}^2}+\frac{R^2\mathrm{SE}(R_{\mathrm{ref}})^2}{R_{\mathrm{ref}}^4}.
\end{equation}
Figure~2 shows nominal pointwise 90\% normal intervals ($\pm1.645$ SE); Fig.~4 shows $\pm2$ SE of absolute rates. Figure~\ref{fig:lifetime-retention} includes independent reference uncertainty in the rate ratios. Points sharing a reference are correlated. Five batches quantify sampling variability, not convergence with increasing pool size.

\subsection*{Capacity for 90\% rate retention}
Table~\ref{tab:crossings} gives the sampled crossings of 90\% rate retention. At 32 dB and $d=0$, the first tested capacity already exceeds the threshold, so $C_{90}\le128$ in the estimated scan. Only the two $d=10^{-4}$ brackets separate the threshold by twice the SE on both sides; the other crossings do not resolve exact integer capacity requirements.
\begin{table}[htbp]
\centering
\caption{\textbf{Sampled 90\% capacity crossings.} Rates are in $\mathrm{s}^{-1}$. Uncertainties are one standard error. $C_-$ is the preceding sampled capacity and $C_+$ the first capacity with estimated $Q\ge0.90$. A dash indicates that the threshold was already exceeded at the smallest tested capacity.}
\label{tab:crossings}
\small
\setlength{\tabcolsep}{4pt}
\begin{tabular}{ccccccc}
\toprule
$\mathcal L$ (dB)&$d$&$R_2(\infty,d)$&$C_-$&$Q(C_-)$&$C_+$&$Q(C_+)$\\
\midrule
25 & $0$ & $(1.444\pm0.009)\times10^{-1}$ & 184 & $0.8895\pm0.0112$ & 188 & $0.9236\pm0.0089$ \\
25 & $10^{-4}$ & $(8.640\pm0.093)\times10^{-2}$ & 700 & $0.8735\pm0.0132$ & 750 & $0.9405\pm0.0156$ \\
25 & $10^{-3}$ & $(3.460\pm0.012)\times10^{-4}$ & 1750 & $0.8993\pm0.0063$ & 1800 & $0.9075\pm0.0070$ \\
32 & $0$ & $(8.160\pm0.111)\times10^{-3}$ & -- & -- & 128 & $0.9907\pm0.0145$ \\
32 & $10^{-4}$ & $(6.423\pm0.042)\times10^{-4}$ & 600 & $0.8418\pm0.0085$ & 700 & $0.9856\pm0.0075$ \\
32 & $10^{-3}$ & $(1.008\pm0.004)\times10^{-7}$ & 1800 & $0.8899\pm0.0054$ & 2000 & $0.9040\pm0.0056$ \\
\bottomrule
\end{tabular}
\end{table}

\subsection*{Detected rates and retrieval lifetime}
\begin{figure}[htbp]
\centering\includegraphics[width=0.90\textwidth]{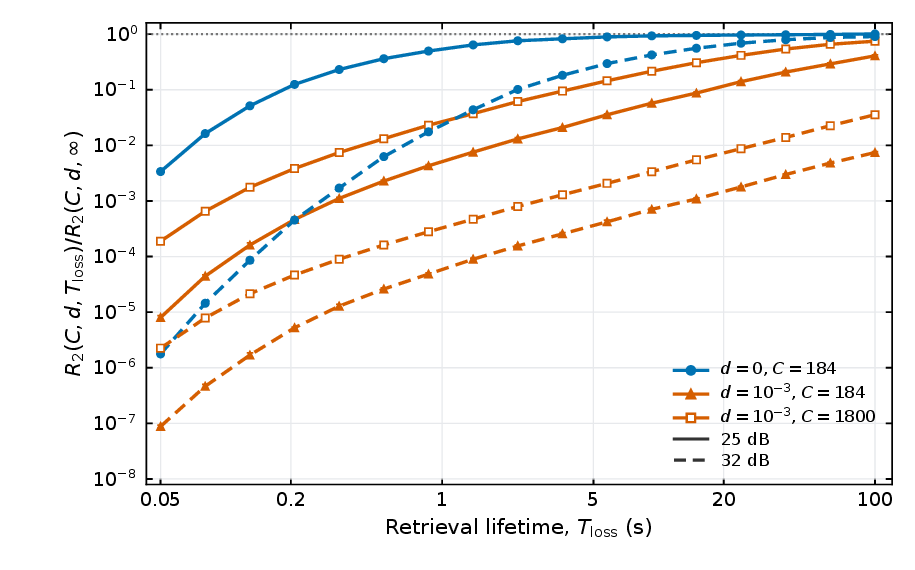}
\caption{\textbf{Fraction of the detected rate retained at finite retrieval lifetime.} The parameters are those of Fig.~4 of the main text. Solid curves denote 25 dB per arm and dashed curves denote 32 dB. Each rate is divided by its independently estimated rate at $\Tloss=\infty$ for the same $\mathcal L$, $d$ and $C$. Bars span two standard errors, including the independent reference uncertainty. The dotted horizontal guide at unity is the rate without retrieval decay.}
\label{fig:lifetime-retention}
\end{figure}

Table~\ref{tab:selected} gives the endpoint rates of the lifetime scan and independent no-decay rates at the same capacities. Figure~\ref{fig:lifetime-retention} shows the corresponding rate ratios.
\begin{table}[htbp]
\centering
\caption{\textbf{Detected rates at fixed memory capacities.} All rates are in $\mathrm{s}^{-1}$ with one-standard-error uncertainties. The zero-storage-time survival $\eta_0\sq=0.64$ remains included in every calculation.}
\label{tab:selected}
\small
\setlength{\tabcolsep}{4pt}
\begin{tabular}{cccccc}
\toprule
$\mathcal L$ (dB)&$d$&$C$&$R_2(\Tloss=\infty)$&$R_2(0.05\,\mathrm{s})$&$R_2(100\,\mathrm{s})$\\
\midrule
25 & $0$ & 184 & $(1.299\pm0.006)\times10^{-1}$ & $(4.383\pm0.083)\times10^{-4}$ & $(1.310\pm0.007)\times10^{-1}$ \\
25 & $10^{-3}$ & 184 & $(6.892\pm0.056)\times10^{-5}$ & $(5.516\pm0.216)\times10^{-10}$ & $(2.804\pm0.052)\times10^{-5}$ \\
25 & $10^{-3}$ & 1800 & $(3.131\pm0.014)\times10^{-4}$ & $(5.895\pm0.123)\times10^{-8}$ & $(2.339\pm0.013)\times10^{-4}$ \\
32 & $0$ & 184 & $(7.898\pm0.100)\times10^{-3}$ & $(1.400\pm0.054)\times10^{-8}$ & $(7.147\pm0.098)\times10^{-3}$ \\
32 & $10^{-3}$ & 184 & $(1.898\pm0.017)\times10^{-8}$ & $(1.671\pm0.044)\times10^{-15}$ & $(1.409\pm0.022)\times10^{-10}$ \\
32 & $10^{-3}$ & 1800 & $(8.900\pm0.038)\times10^{-8}$ & $(2.004\pm0.028)\times10^{-13}$ & $(3.163\pm0.030)\times10^{-9}$ \\
\bottomrule
\end{tabular}
\end{table}

\subsection*{Independent checks of the numerical rates}
For unlimited capacity and $\Tloss=\infty$, the elementary preparation time is $\tau+U$, with $U\sim\operatorname{Exp}(r)$. The characteristic function of the duration of a first-level swap attempt is
\begin{equation}
\phi_D(\omega)=e^{\mathrm i\omega(\tau+\sigma_1)}\frac{2r}{2r-\mathrm i\omega}\frac{r}{r-\mathrm i\omega}.
\end{equation}
Since $a_1=\beta h^2$ is independent of duration in this limit, the characteristic function of the preparation time after retries is $\phi_T=a_1\phi_D/[1-(1-a_1)\phi_D]$. For two independent such times,
\begin{equation}
\E[\max(T_A,T_B)]=\E[T_A]+\frac1\pi\int_0^\infty\frac{1-|\phi_T(\omega)|^2}{\omega^2}\dd\omega.
\end{equation}
The detected rate then follows from Eq.~\eqref{eq:batchrate} in the infinite-sample limit, with numerator per pair $b\ed^4(x/h)^4$. Table~\ref{tab:checks} compares the resulting rates with the six independent unlimited-capacity simulations. The largest relative difference is 1.51\%. The independently sampled rates without retrieval decay at the six fixed lifetime capacities differ from the corresponding capacity-scan estimates by at most 1.98\% (1.41 combined standard errors).

\begin{table}[htbp]
\centering
\caption{\textbf{Unlimited-capacity checks.} The numerical renewal calculation uses the integral above and no empirical sample pool. Rates are in $\mathrm{s}^{-1}$.}
\label{tab:checks}
\small
\begin{tabular}{ccccc}
\toprule
$\mathcal L$ (dB)&$d$&Renewal rate&Monte Carlo rate&Relative difference (\%)\\
\midrule
25 & $0$ & $1.4332\times10^{-1}$ & $(1.444\pm0.009)\times10^{-1}$ & +0.77 \\
25 & $10^{-4}$ & $8.7524\times10^{-2}$ & $(8.640\pm0.093)\times10^{-2}$ & -1.28 \\
25 & $10^{-3}$ & $3.4610\times10^{-4}$ & $(3.460\pm0.012)\times10^{-4}$ & -0.03 \\
32 & $0$ & $8.0396\times10^{-3}$ & $(8.160\pm0.111)\times10^{-3}$ & +1.50 \\
32 & $10^{-4}$ & $6.3279\times10^{-4}$ & $(6.423\pm0.042)\times10^{-4}$ & +1.51 \\
32 & $10^{-3}$ & $1.0007\times10^{-7}$ & $(1.008\pm0.004)\times10^{-7}$ & +0.75 \\
\bottomrule
\end{tabular}
\end{table}

At 32 dB and $d=10^{-3}$ the first-level swap probability is small. As an additional diagnostic, an independent pool of 16000 elementary preparation samples is used to calculate the first-level acceptance probability $a_1$, mean preparation time $\bar T_1=\E[D_1]/a_1$ and mean joint endpoint retrieval probability $\bar X_1$. Approximating the preparation time after many retries by an exponential law of mean $\bar T_1$, independent of the final successful attempt, gives
\begin{equation}
R_2\simeq\frac{b\ed^4 e^{-2\gamma\sigma_2}\bar X_1^2}{(1+2\gamma\bar T_1)(3\bar T_1/2+\sigma_2)}.
\end{equation}
At $C=184$ and $1800$, for $\Tloss=0.05$ and 100 s, this diagnostic differs from the simulations by at most 2.8\%. The approximation is used only for this check; the plotted calculations retain the sampled preparation times and their correlations with retrieval probabilities.

\subsection*{Larger-sample 25 dB benchmark}
A separate benchmark at 25 dB selected $C=184$ and 1800 for $d=0$ and $10^{-3}$, respectively. The estimated rate ratios were $0.905717\pm0.001281$ and $0.904003\pm0.001229$, both above 0.90 by more than two SE; the preceding capacities (180 and 1750) were below 0.90 by more than two SE. These capacities are held fixed in Fig.~4. The benchmark used 8000--64000 elementary and 40000--320000 accepted level-1 samples per batch (eight or sixteen batches) for capacity, and eight batches of 16000--64000 and 80000--320000 samples, respectively, for lifetime. Seven targeted pool-size comparisons met the criteria $|R_b-R_a|/\sqrt{\mathrm{SE}_a^2+\mathrm{SE}_b^2}\le3$, $|R_b-R_a|/R_b\le0.10$ and $\mathrm{SE}_b/R_b\le0.05$ (larger pool $b$); at $(d,C,\Tloss)=(10^{-3},192,0.05~\mathrm{s})$ the rate changed by 1.89\% (1.71 combined SE) between pools of 16000/80000 and 32000/160000 samples. These tests do not establish convergence of the two-loss scans at every point.

For ideal memories, deterministic swaps, zero communication delays and independent exponential elementary waiting times of rate $r$, the preparation time is the maximum of the $2^n$ elementary waiting times, giving
\begin{equation}
R_n=\frac{r}{H_{2^n}},\qquad H_m=\sum_{j=1}^m\frac1j.
\label{eq:nested-ideal}
\end{equation}
The benchmark reported agreement for two, four and eight links, and agreement within 2.87 batch SE with Eq.~\eqref{eq:twoR} for four two-link settings.

\section{Memory access during confirmation}
\label{app:memoryaccess}
The controller requires independently addressable memory modes and on-demand retrieval~\cite{Simon2007,Boone2015,Jiang2019RandomAccess,Zhang2024Programmable,Afzelius2009,Jobez2016Multimode}. Each herald reserves a mode until classical confirmation, irrespective of photon arrival. Unmatched modes are released without disturbing other stored photons; selected qubits remain stored until swapping. At an intermediate station, the two selected outputs must be routed into the modes required for interference for the Bell state measurement. Memories with collective readout or a prescribed output order require additional routing or independently controlled banks to provide the same access. Any switching, readout and reset times must be included in the timing model.

\begingroup
\small
\setlength{\bibsep}{1pt}
\bibliographystyle{naturemag}
\bibliography{references}
\endgroup